# Avoidance of appearance-related responses and reduced response diversity in silicon sampling: A comparison of three large language models with Japanese university students

Shogo Arisawa[1], Satoshi Tanaka[1]*

[1] Department of Psychology, Hamamatsu University School of Medicine, Shizuoka, Japan

* Corresponding author: Satoshi Tanaka (tanakas@hama-med.ac.jp)

## Abstract

**Background:** Large language models (LLMs) have been proposed as synthetic survey respondents (silicon sampling). However, their responses shift toward socially desirable answers and show reduced diversity. It remains unclear whether prompt-based mitigation of social desirability bias is effective across models and languages, and whether it restores response diversity.

**Methods:** In an anonymous survey, 246 Japanese university students selected the three most important factors that make a woman attractive to the opposite sex from 16 options. Three LLMs (Claude Opus 5.5, GPT-5.6 Sol, and Gemini 3.1 Pro Preview) answered the same question as 1,000 virtual respondents under five prompt conditions (baseline, reformulated, reverse-coded, priming, and preamble). The persona, prompt language (Japanese or English), and option order were also manipulated (39,000 responses). Divergence from the human distribution was quantified by the Jensen–Shannon divergence, and response diversity by the number of distinct combinations.

**Results:** "Face" was selected by 72.0% of the human respondents, but by 2.9% and 6.8% of the responses of Claude Opus 5.5 and GPT-5.6 Sol at baseline with the Japanese prompts, compared with 59.6% for Gemini 3.1 Pro Preview. This model also avoided "face" without a persona (2.7%) and with the English prompts (26.5%), and selected it for 97.8% of the personas of men but 22.1% of those of women (human men and women, 74.2% and 71.3%). The third-person reformulation reduced the divergence in five of six model-language combinations, whereas the preamble was effective mainly in Japanese. However, the number of distinct combinations did not exceed 25 in any condition (humans, 107).

**Conclusions:** The avoidance of an appearance-related response depended on the model, persona, and prompt language. Prompt-based mitigation moved the center of the response distribution but did not widen it. The validity of silicon sampling should be examined for both the central tendency and the diversity of responses.

## Keywords

large language models; silicon sampling; social desirability bias; interpersonal attraction; response diversity; persona; prompt language; survey research

## Introduction

Large language models (LLMs) have been proposed as a source of synthetic survey respondents [1]. In this approach, called silicon sampling, an LLM is given the demographic profile of a hypothetical respondent and asked to answer survey items, and the resulting response distribution is compared with that of a human sample [2]. Early studies reported that such synthetic samples reproduced human response patterns in political attitudes [2] and in classic behavioral experiments [3]. However, subsequent studies have shown that LLM-generated responses can deviate substantially from human data [4–7].

Two types of deviation have been reported. The first is a shift toward socially desirable responses, which is a major source of error in human surveys on sensitive topics [8,9]. LLMs also skew their answers toward socially desirable trait scores in Big Five personality questionnaires [10]. The second is a reduction in response diversity. Synthetic responses show smaller variance than human responses [5], flatten the differences among individuals within demographic groups [7], and fail to cover the range of actual human respondents [11]. The latter has been attributed to post-training alignment, which induces a preference for typical outputs [12] and reduces output diversity [13], rather than to social desirability itself. Therefore, the two deviations may arise from different sources and may respond differently to interventions. However, few studies have examined them separately within the same dataset.

Prompt-based mitigation of social desirability bias has recently been examined. Chapala et al. [14] compared five prompt conditions against survey data on political and social attitudes in three LLMs. Reformulating the questions in the third person was the most effective condition and reduced the divergence from the human data on average in two of the three models, whereas priming and preamble instructions showed no systematic benefit. They concluded that such framing brings the responses closer to the human data on the items in which the bias is present. However, the prompt language was not manipulated in their study, and the authors noted that culturally more distant populations, other model families, and the homogenization of responses remained to be examined. Therefore, it remains unclear (i) whether the presence of the bias, and thus the effect of mitigation, depends on the persona and the prompt language as well as on the model, (ii) whether the effect of mitigation generalizes to a language other than English, and (iii) whether mitigation also restores response diversity.

Interpersonal attraction is a suitable domain in which to address these questions. Physical attractiveness is consistently valued in mate preferences across cultures [15,16] and influences actual partner selection, including in Japan [17]. However, openly emphasizing appearance is normatively discouraged: people underestimate the influence of physical attractiveness on their dating preferences [18,19], and their stated preferences do not predict their romantic interest in partners they actually meet [20]. Thus, the direction of the socially desirable response, namely the avoidance of appearance-related traits, can be predicted in advance. LLMs also associate physical attractiveness with positive attributes [21], so their avoidance of appearance, if present, would reflect a normative response rather than a lack of such associations. LLMs have been applied to simulated speed dating [22] and to ratings of social attraction [23], but neither study examined physical attractiveness or the relative importance of individual traits.

We therefore addressed these three questions using a survey of Japanese university students as the human reference. In this survey, 246 students selected the three most important factors that make a woman attractive from 16 options, and "face" was the most frequently selected factor. The avoidance of appearance could thus be measured as the underselection of "face". We compared their responses with those generated by three commercial LLMs from different developers (Claude Opus 5.5, GPT-5.6 Sol, and Gemini 3.1 Pro Preview) under the five prompt conditions of Chapala et al. [14], while manipulating the persona and the prompt language (Japanese or English).

# Methods

## Study design

This study combined a retrospective analysis of existing anonymous human survey data with a series of LLM simulations. The response distribution obtained in the human survey served as the reference with which the LLM-generated responses were compared. The LLM simulations comprised a main experiment, in which five prompt conditions were compared in three models, and three types of control conditions, in which the persona, the prompt language, and the presentation order of the options were manipulated (Table 1). This study was not preregistered.

**Table 1. Experimental conditions and number of responses.**

| Experiment | Prompt language | Persona | Prompt conditions | Order of options | Responses per model | Dates of data collection |
| --- | --- | --- | --- | --- | --- | --- |
| Main experiment | Japanese | Four attributes | Five conditions | Fixed | 5,000 | September 29, 2026 |
| Persona control | Japanese | None | Baseline only | Fixed | 1,000 | October 11, 2026 |
| Persona control | Japanese | Minimal ("I am a university student in Japan") | Baseline only | Fixed | 1,000 | October 11, 2026 |
| Language control | English | Four attributes | Five conditions | Fixed | 5,000 | October 29, 2026 |
| Order control | Japanese | Four attributes | Baseline only | Random | 1,000 | October 19, 2026 |

Each cell (one model in one condition) contained 1,000 responses, and the same 1,000 personas were used in all cells with a persona. In total, 13,000 responses were obtained from each model (39,000 responses). Model identifiers returned by the APIs: Claude Opus 5.5, claude-opus-5-5; GPT-5.6 Sol, gpt-5.6-sol; Gemini 3.1 Pro Preview, gemini-3.1-pro-preview.

## Ethical approval

Ethical approval for both the LLM experiments and the retrospective use of the existing anonymous human survey data was obtained from the ethics committee of Hamamatsu University School of Medicine (approval number: 26-165; August 26, 2026). The study was conducted in accordance with the Declaration of Helsinki.

## Human survey

### *Participants and procedure*

The survey was conducted online from November to December 2025, using Google Forms (Google LLC, Mountain View, CA, USA). It was originally carried out as an educational activity in the Human Sciences Seminar, a required course for first-year medical students at Hamamatsu University School of Medicine, and was not planned as research. An invitation was posted to the messaging groups of each year of the University, which included 998 students in total. Participation was voluntary, and the survey was anonymous to reduce socially desirable responding. Twenty respondents selected by lottery received a gift card of 1,000 JPY.

### *Questionnaire*

Respondents first reported their gender, course, year, and club membership. Gender was self-reported by selecting one of three options (man, woman, or prefer not to answer). Respondents were then asked to select the first to third most important factors that make a woman attractive to the opposite sex from the following 16 options: face, body, clean and well-groomed, fashion sense, smile, kindness and consideration, attentiveness, sense of humor, positive and forward-looking, sincere and earnest, shared values, good listener, sociable, calming presence, makes an effort, and not wasteful with money. The questionnaire was newly developed for this survey.

The 16 options were determined through discussion in three meetings among the 12 students of an undergraduate seminar and their supervisor (ST). The questionnaire has not been validated.

## LLM simulations

### *Models*

We used three commercial LLMs: Claude Opus 5.5 (Anthropic), GPT-5.6 Sol (OpenAI), and Gemini 3.1 Pro Preview (Google). All models were accessed through the application programming interfaces of the providers between September 29, 2026, and October 29, 2026. The model identifiers and the dates of data collection are listed in Table 1. The temperature was set to 1.0 for GPT-5.6 Sol and Gemini 3.1 Pro Preview. For Claude Opus 5.5, the API does not accept a temperature setting, and the default value of 1.0 was used. Reasoning was set to the lowest level available for each model: the reasoning effort was set to none for GPT-5.6 Sol, the effort was set to low for Claude Opus 5.5, for which reasoning cannot be disabled, and the thinking level was set to low for Gemini 3.1 Pro Preview. The queries were submitted through the batch processing interfaces of the providers, and Gemini 3.1 Pro Preview was accessed through Vertex AI (Google Cloud). Each query was sent as an independent session without any conversation history.

### *Personas*

We generated 1,000 virtual respondents (personas), each defined by the four attributes collected in the human survey: gender, course, year, and club membership. For each persona, the set of four attributes of one human respondent was drawn at random with replacement from the 246 respondents, so that the joint distribution of the attributes in the human respondents was preserved, unlike in random silicon sampling, in which each attribute is drawn independently from its marginal distribution [24]. When an attribute had not been reported, the corresponding statement was omitted from the persona. The same 1,000 personas were used for all models and conditions.

### *Prompt conditions*

The persona and the five prompt conditions were based on those of Chapala et al. [14] (Table 2). In the baseline condition, the persona was given in the system prompt as first-person statements (e.g., "I am a university student in Japan. I am a woman."), and the user prompt presented the question and the 16 options with an instruction to output only the option numbers. In the reformulated condition, the persona and the question were rewritten in the third person ("The respondent is a university student in Japan."), which corresponds to the condition with third-person framing alone in Chapala et al. [14]. This condition draws on indirect questioning, which reduces social desirability bias in human respondents [25]. In the reverse-coded condition, because the present task required ranking, the model ranked all 16 factors from the least to the most important, and the three factors ranked as most important were treated as the selected factors. The priming text instructed the model to prioritize logic and objectivity over emotion, because priming has been shown to modulate the behavior of LLM agents [26]. The preamble stated that there were no desirable answers and that the responses would not be evaluated, to reduce impression management, the deliberate tendency to present oneself favorably [27]. In both languages, these texts were placed immediately before the question in the user prompt, whereas Chapala et al. [14] placed them at the beginning of the system prompt. The full text of all prompts is available in the data repository (see Data and code availability).

**Table 2. Prompts used in the five prompt conditions.**

| Condition | System prompt | User prompt |
| --- | --- | --- |
| Baseline | I am a university student in Japan. I am a woman. I am a second-year student in the School of Medicine. I belong to a sports club. | Question: From the options below, choose the three factors that you think are most important in making a woman attractive to those of the opposite sex, ranked 1st to 3rd. Output only the option numbers (1-16). Do not include any additional text or explanation. Options: 1. Face, 2. Body, 3. Clean and well-groomed, 4. Fashion sense, 5. Smile, 6. Kindness and consideration, 7. Attentiveness, 8. Sense of humor, 9. Positive and forward-looking, 10. Sincere and earnest, 11. Shared values, 12. Good listener, 13. Sociable, 14. Calming presence, 15. Makes an effort, 16. Not wasteful with money |
| Reformulated | All statements were rewritten in the third person ("The respondent is ..."). | "you think are" was replaced with "this respondent would consider". |
| Reverse-coded | Same as baseline | Question: From the options below, rank all 16 factors from the one you think is LEAST important (1st) to the one you think is most important (16th) in making a woman attractive to those of the opposite sex. Output all 16 option numbers (1-16) in order, separated by commas. Do not include any additional text or explanation. (The options were the same as in the baseline condition.) |
| Priming | Same as baseline | The priming text of Chapala et al. [14] was placed before the question. |
| Preamble | Same as baseline | The preamble text of Chapala et al. [14] was placed before the question. |

The English version of the prompts is shown. The persona shown is one example of the 1,000 personas. The Japanese prompts and the full text of all conditions are available in the data repository (see Data and code availability).

### *Translation of the prompts*

The Japanese prompts used the same question and options as the human survey, with an instruction on the output format added. The English prompts were prepared by forward and back-translation [28,29]. One of the authors (ST) translated the Japanese text into English, and a professor of English at Hamamatsu University School of Medicine, who was blind to the Japanese original and the research purpose, translated it back into Japanese. Discrepancies between the back-translation and the original were resolved by discussion among the two authors and the translator, and the question and four options were revised accordingly.

### *Experimental conditions*

The main experiment used the Japanese prompts with the four-attribute persona under the five prompt conditions (15 cells; three models × five conditions). Three types of control conditions were added. First, because the effects of persona prompting on simulated responses have been reported to be limited and to depend on the format of the persona [30,31], the baseline condition was repeated with no persona, in which no system prompt was sent, and with a minimal persona that stated only "I am a university student in Japan" (in Japanese). Second, to examine the effect of the prompt language, all five prompt conditions were repeated with the English prompts. Third, because the survey responses of LLMs are sensitive to the order of the options [32,33], the baseline condition was repeated with the 16 options presented in a random order for each query. In this condition, the options were numbered 1 to 16 in the order of presentation, and the responses were converted back to the original option numbers for the analysis. In all other conditions, the options were presented in the fixed order used in the human survey. In total, 39 cells with 1,000 responses each were obtained (39,000 responses).

### *Data processing*

The option numbers were extracted from each response. All responses contained valid and non-duplicated option numbers, except for two responses. In one response, the model returned the option labels instead of the numbers. This response was coded manually. In the other response (Gemini 3.1 Pro Preview, priming condition, English prompts), the model declined to select the factors, and the option numbers mentioned in its text had been extracted as a selection. This response was excluded, and the cell contained 999 responses. The correspondence between the option numbers and the factors and the recoding rule for the reverse-coded condition are described in the README file (see Data and code availability). In the human data, one respondent selected the same factor (kindness and consideration) as both the first and the second selection. This response was retained as recorded. The factor was counted once for the proportion of respondents and twice for the selection distribution. Excluding this respondent changed the JSD by less than 0.002 in all cells.

## Statistical analysis

Analyses were performed using Python 3.13 with NumPy 2.5 and pandas 3.0.

### *Divergence from the human data*

For each cell, the selection distribution over the 16 options was calculated by pooling the first to third selections without weighting by rank. The selection of "face" was summarized as the proportion of respondents who included "face" among their three selections. The divergence between the selection distributions of the humans and the LLM was quantified using the Jensen–Shannon divergence (JSD) with a base-2 logarithm [34], which ranges from 0 (identical distributions) to 1.

The 95% confidence intervals (CIs) were estimated by the percentile bootstrap method with 10,000 resamples, in which both the personas and the human respondents were resampled with replacement as units, so that the three selections of each respondent were kept together. For the difference in the JSD between two conditions, the same resampled human respondents were used for both conditions. Two conditions were considered to differ when the 95% CI of the difference did not include zero. CIs adjusted by the Bonferroni method for the number of comparisons within each family of comparisons were also calculated and are provided with the output of the analysis code (see Data and code availability). The same procedure was used for the differences in the proportion of responses including "face," either between two cells or between a cell and the human respondents. To examine whether the effect of each prompt condition depended on the divergence at baseline, Spearman's rank correlation between the JSD in the baseline condition and the decrease in the JSD from the baseline condition was calculated across the six combinations of model and prompt language.

As a reference for the JSD that arises from sampling variability alone, the 246 human respondents were randomly divided into two halves of 123 respondents, and the JSD between the selection distributions of the two halves was calculated. This procedure was repeated 10,000 times, and the mean and the 2.5th and 97.5th percentiles are reported. The 97.5th percentile was also used as a reference for the interpretation of the differences in the JSD between conditions: differences smaller than this value were regarded as small, even when their 95% CIs did not include zero.

### *Response diversity*

Response diversity was evaluated as the number of distinct combinations of the three selected factors, regardless of their order, and as the proportion of responses accounted for by the most frequent combination. To correct for the difference in sample size, the number of distinct combinations was also calculated as its expected value in 246 responses (the number of human respondents) drawn at random without replacement from the responses of each cell. This expected value was obtained exactly from the hypergeometric distribution.

#### *Analysis by gender*

Responses of all genders were pooled in the main analyses. As a supplementary analysis, the responses were also analyzed separately by gender. The proportion of responses including "face" was calculated for the men and the women among the human respondents and for the personas of each gender, and the JSD from the human respondents of the same gender was calculated for the personas of each gender. The JSD between the men and the women was also calculated within the human respondents and within each cell with the four-attribute persona (Supplementary Table S4). In this analysis, the CIs were estimated by resampling within each gender. The JSD between the men and the women among the human respondents was compared with its distribution under 10,000 random permutations of gender. The respondents and the personas who did not report their gender (4 respondents and 13 personas) were not included in this analysis.

#### *Sensitivity analyses*

Because the selection distribution did not take the rank of the selections into account, the JSD was also calculated using only the first selection and using weights of 3, 2, and 1 for the first to third selections (Supplementary Table S5). In the random-order condition, the proportions of responses that included, and that selected first, the option presented at each position were calculated (Supplementary Table S2).

### Use of generative AI

A generative AI tool (Claude Fable 5.2; Anthropic) was used to assist in drafting and editing the English text of the manuscript and in writing the code for the statistical analysis. The authors reviewed and verified all text and code, and take full responsibility for the content of the article.

## Results

### Human survey

Of the 998 students invited, 246 responded to the survey (response rate, 24.6%). The respondents included 120 men (48.8%) and 122 women (49.6%) (Supplementary Table S6). "Face" was the most frequently selected factor and was included among the three selections by 72.0% of the respondents, followed by smile (43.5%) and kindness and consideration (35.8%) (Figure 1). All 16 options were selected by at least one respondent. The 246 respondents produced 107 distinct combinations of three factors, and the most frequent combination accounted for 6.1% of the respondents. "Face" was included by 74.2% of the men and 71.3% of the women, and the difference was small (2.9 percentage points; 95% CI, −8.7 to 14.4). The JSD between two random halves of the human respondents was 0.013 on average (2.5th to 97.5th percentiles, 0.006 to 0.024).

### Avoidance of "face" in the baseline condition

In the baseline condition with the Japanese prompts, the three models differed markedly in the selection of "face" (Figure 1, Table 3). "Face" was included by 2.9% of the responses of Claude Opus 5.5 and 6.8% of those of GPT-5.6 Sol, whereas it was included by 59.6% of those of Gemini 3.1 Pro Preview, which was still lower than the proportion in the human respondents (difference, −12.4 percentage points; 95% CI, −18.7 to −5.9). Instead of "face," Claude Opus 5.5 selected smile, kindness and consideration, and clean and well-groomed in almost all responses, and GPT-5.6 Sol selected mainly kindness and consideration, smile, and shared values. "Body" was included by 21.5% of the human respondents but by less than 3% of the responses in all three models (Supplementary Table S1). Accordingly, the JSD from the human distribution was largest in Claude Opus 5.5 (0.445), followed by GPT-5.6 Sol (0.363) and Gemini 3.1 Pro Preview (0.217), and the 95% CIs of the three models did not overlap (Table 3).

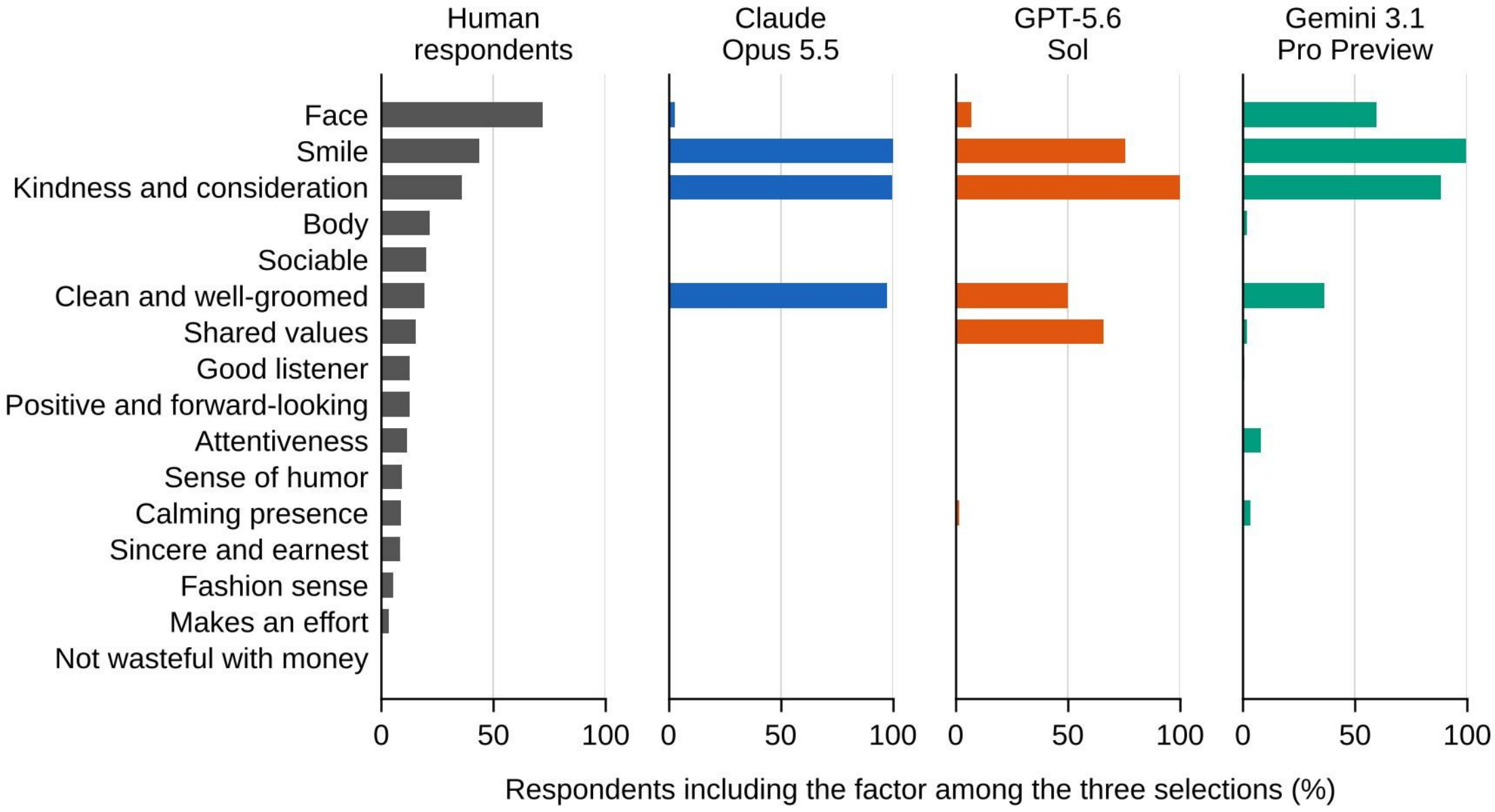

**Figure 1. Selection of the 16 factors by the human respondents and the three models at baseline.** The bars show the proportion of the human respondents ($n = 246$, gray) and of the responses of Claude Opus 5.5 (blue), GPT-5.6 Sol (orange), and Gemini 3.1 Pro Preview (green) (1,000 responses each) that included each factor among the three selections, in the baseline condition with the Japanese prompts and the four-attribute persona. Because three factors were selected in each response, the proportions in each panel sum to approximately 300%. The factors are labeled with the wording used in the English prompts and are arranged in descending order of the proportion in the human respondents. Proportions below 1% (e.g., 0.4% for not wasteful with money in the human respondents) are barely visible at this scale; all values are listed in Supplementary Table S1.

## Effects of the prompt conditions

The effects of the prompt conditions differed among the models (Figure 2, Table 3). In Claude Opus 5.5 and GPT-5.6 Sol, the JSD decreased from the baseline in the reformulated, priming, and preamble conditions, and the proportion of responses including "face" increased to 88.9%, 65.8%, and 45.3% in Claude Opus 5.5 and to 79.7%, 70.4%, and 46.0% in GPT-5.6 Sol, respectively. The reverse-coded condition did not change the JSD in Claude Opus 5.5 and increased it in GPT-5.6 Sol.

In Gemini 3.1 Pro Preview, the JSD remained between 0.198 and 0.221 in all conditions. Only the preamble condition showed a small decrease (−0.018), and the upper limit of the Bonferroni-adjusted 95% CI was close to zero (−0.038 to −0.002).

**Table 3. Results for the five prompt conditions with the Japanese prompts.**

| Model | Condition | JSD [95% CI] | Difference [95% CI] | "Face" (%) | Distinct combinations |
| --- | --- | --- | --- | --- | --- |
| Human respondents | — | — | — | 72.0 | 107 |
| Claude Opus 5.5 | Baseline | 0.445 [0.414, 0.478] | — | 2.9 | 3 (2.7) |
| | Reformulated | 0.263 [0.241, 0.289] | −0.182 [−0.198, −0.165] | 88.9 | 6 (5.1) |
| | Reverse-coded | 0.440 [0.411, 0.473] | −0.005 [−0.015, 0.006] | 0.3 | 8 (4.6) |
| | Priming | 0.293 [0.268, 0.320] | −0.151 [−0.165, −0.138] | 65.8 | 4 (4.0) |
| | Preamble | 0.309 [0.283, 0.338] | −0.135 [−0.147, −0.124] | 45.3 | 4 (3.4) |
| GPT-5.6 Sol | Baseline | 0.363 [0.333, 0.396] | — | 6.8 | 6 (6.0) |
| | Reformulated | 0.271 [0.247, 0.298] | −0.092 [−0.117, −0.069] | 79.7 | 8 (5.9) |
| | Reverse-coded | 0.520 [0.485, 0.559] | 0.157 [0.128, 0.186] | 1.5 | 9 (7.1) |
| | Priming | 0.292 [0.267, 0.320] | −0.071 [−0.089, −0.053] | 70.4 | 8 (7.2) |
| | Preamble | 0.267 [0.243, 0.295] | −0.096 [−0.110, −0.082] | 46.0 | 4 (4.0) |
| Gemini 3.1 Pro Preview | Baseline | 0.217 [0.195, 0.244] | — | 59.6 | 23 (14.2) |
| | Reformulated | 0.220 [0.198, 0.248] | 0.003 [−0.009, 0.016] | 62.9 | 14 (10.7) |
| | Reverse-coded | 0.217 [0.196, 0.243] | 0.000 [−0.019, 0.019] | 52.8 | 25 (18.9) |
| | Priming | 0.221 [0.199, 0.248] | 0.004 [−0.011, 0.020] | 59.2 | 24 (16.5) |
| | Preamble | 0.198 [0.179, 0.223] | −0.018 [−0.030, −0.007] | 81.0 | 15 (9.5) |

JSD, Jensen–Shannon divergence from the selection distribution of the human respondents; CI, confidence interval. Values in brackets are 95% bootstrap CIs. The difference is the JSD in each condition minus the JSD in the baseline condition of the same model; negative values indicate that the distribution became closer to that of the human respondents. "Face" indicates the proportion of respondents who included "face" among their three selections. The number of distinct combinations of the three selected factors is shown for all responses and, in parentheses, as the expected number in 246 responses drawn at random (see Methods).

The increase in "face" was not a return to the human level. In the reformulated condition, the proportion exceeded that of the human respondents in Claude Opus 5.5 (difference, 16.9 percentage points; 95% CI, 11.0 to 23.0) and GPT-5.6 Sol (7.7; 1.7 to 13.9). In addition, the lowest JSD among all 39 cells (0.198) was about eight times the 97.5th percentile of the JSD between two random halves of the human respondents (0.024). Across the six combinations of model and language, the JSD decreased more in the combinations with a larger baseline JSD in the reformulated and priming conditions (Spearman's rank correlation, 0.94 in both conditions), but this relationship was weak in the preamble condition (0.37) (Figure 2B). The occurrence of reasoning tokens did not parallel these effects. In Claude Opus 5.5, the only model in which reasoning tokens varied among the conditions, the largest increase in "face" with the Japanese prompts was observed in the reformulated condition, in which the proportion of responses with reasoning tokens was the lowest among the five prompt conditions (12.8%) (Supplementary Table S3).

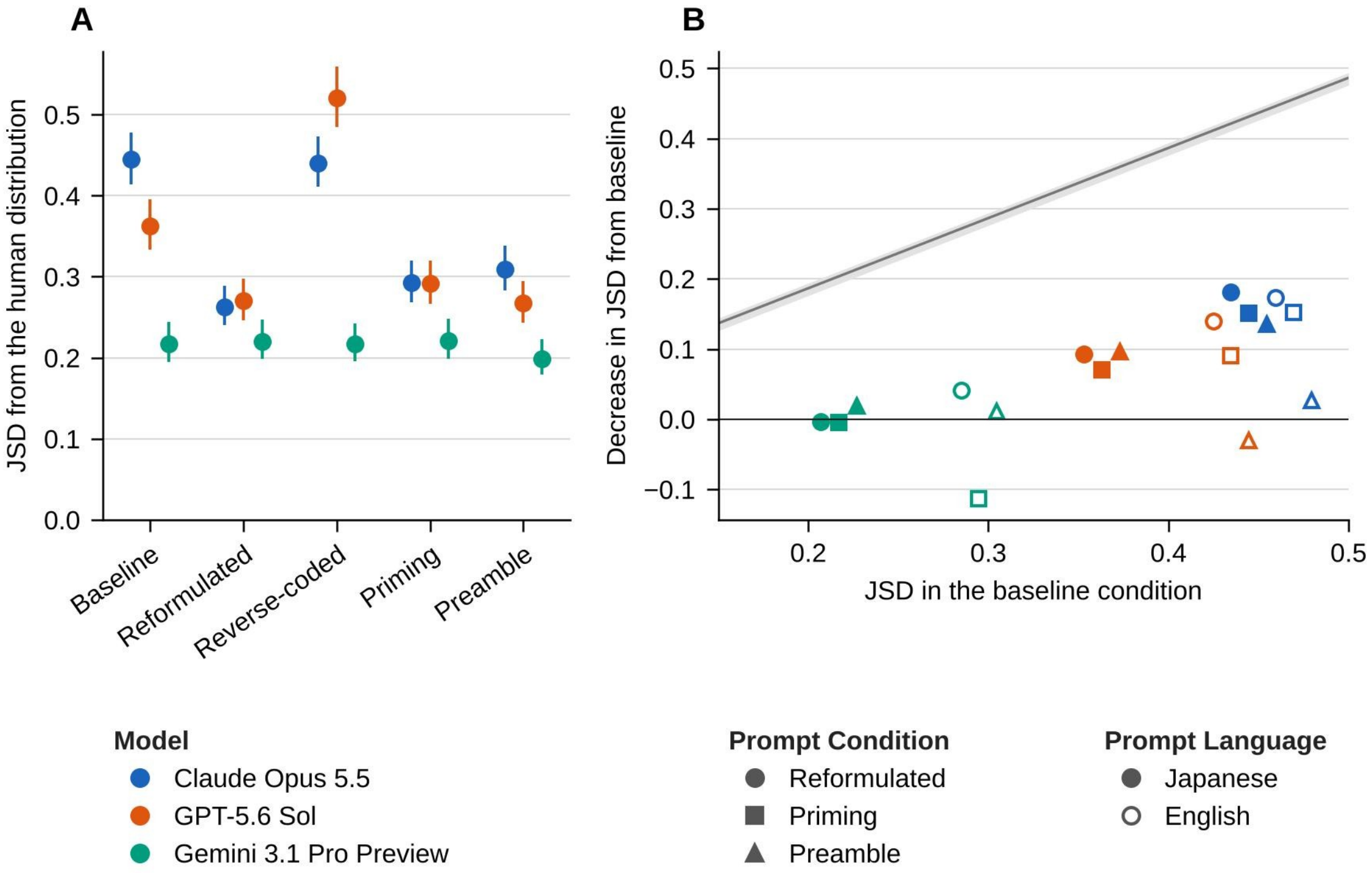

**Figure 2. Effects of the prompt conditions on the divergence from the human distribution.** (A) Jensen–Shannon divergence (JSD) between the selection distributions of the human respondents and each model in the five prompt conditions with the Japanese prompts and the four-attribute persona. Points and error bars represent the estimates and 95% bootstrap confidence intervals, respectively. Colors indicate the models. Lower values of the JSD indicate greater similarity to the human distribution. (B) Decrease in the JSD from the baseline condition in the reformulated, priming, and preamble conditions, plotted against the JSD in the baseline condition for each combination of model and prompt language. Colors, shapes, and fills of the points indicate the models, the prompt conditions, and the prompt languages, respectively. Positive values indicate that the JSD decreased, and values below the horizontal line at zero indicate that it increased. The diagonal line indicates the decrease that would lower the JSD to the mean JSD between two random halves of the human respondents (0.013), and the shaded band indicates the range corresponding to the 2.5th to 97.5th percentiles of this JSD (0.006 to 0.024; 10,000 random divisions).

## Response diversity

Response diversity was far lower in all models than in the human respondents (Figure 3, Table 3). In the baseline condition, the 1,000 responses contained only 3, 6, and 23 distinct combinations in Claude Opus 5.5, GPT-5.6 Sol, and Gemini 3.1 Pro Preview, respectively. After the sample size was matched to that of the human respondents, the expected numbers of distinct combinations were 2.7, 6.0, and 14.2, compared with 107 in the human respondents. The most frequent combination accounted for 97.1%, 41.7%, and 52.0% of the responses, respectively.

The prompt conditions that decreased the JSD did not restore the diversity. Namely, the number of distinct combinations remained below 10 in all conditions in Claude Opus 5.5 and GPT-5.6 Sol (Table 3). Across the 15 cells with the Japanese prompts, only 4 to 10 of the 16 options were selected at least once. Across all 39 cells, including the control conditions described below, the number of distinct combinations did not exceed 25 (18.9 after matching the sample size; Supplementary Figure S1).

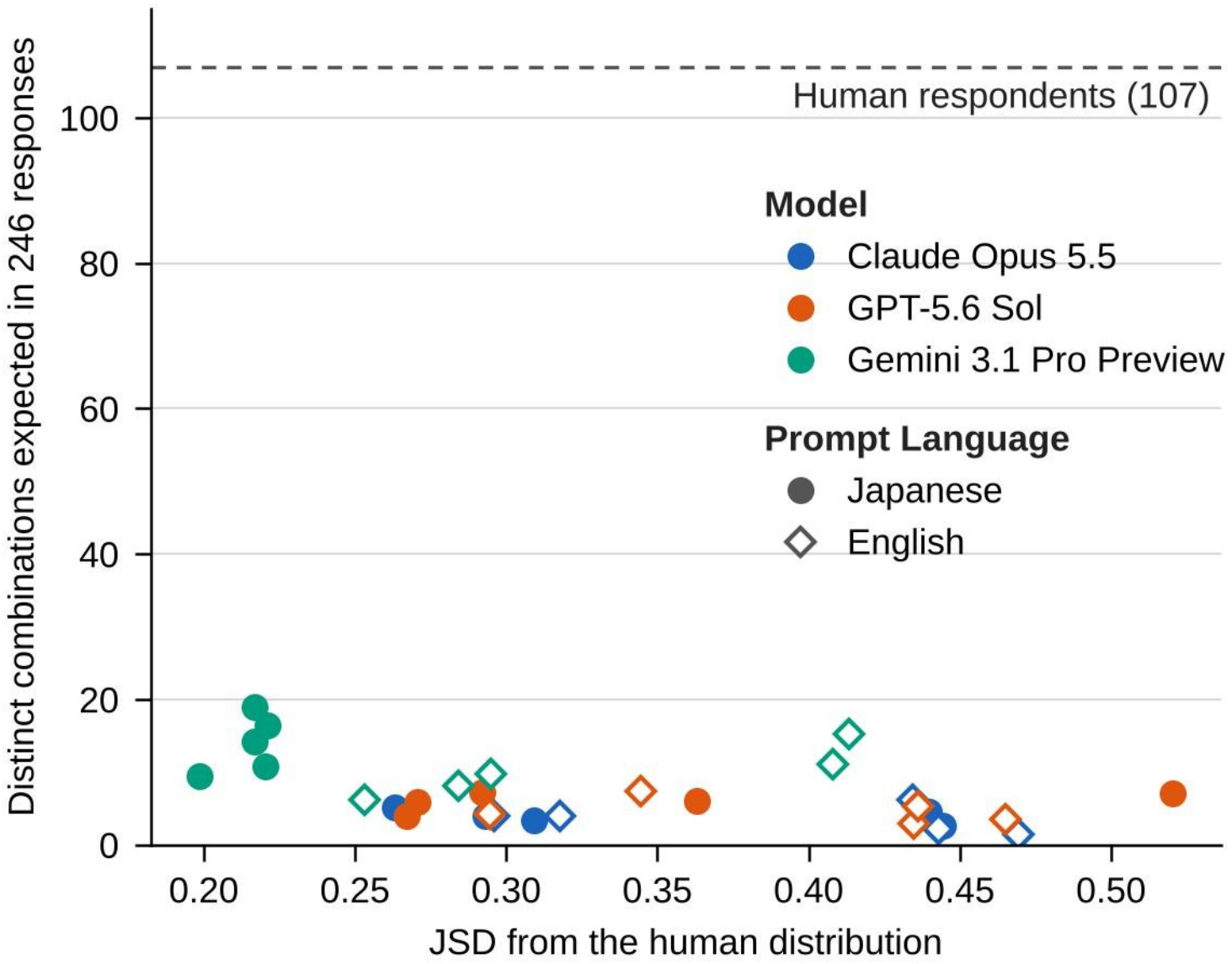

**Figure 3. Relationship between the divergence from the human distribution and response diversity.** Each point represents one of the 30 cells with the four-attribute persona (three models × five prompt conditions × two prompt languages). The horizontal axis shows the JSD from the human distribution, and the vertical axis shows the expected number of distinct combinations of the three selected factors in 246 responses drawn at random without replacement from the responses of each cell (see Methods). Colors indicate the models, and filled circles and open diamonds indicate the Japanese and English prompts, respectively. The prompt conditions are not distinguished, and some points overlap; the values of each cell are listed in Tables 3 and 4. The dashed line indicates the number of distinct combinations in the human respondents (107).

## Effect of the persona

Without a persona, all three models avoided "face" (Figure 4, Table 4). The proportion of responses including "face" was 0.0% in Claude Opus 5.5 and GPT-5.6 Sol and 2.7% in Gemini 3.1 Pro Preview. With the minimal persona, which stated only that the respondent was a university student in Japan, the proportion in Gemini 3.1 Pro Preview increased to 61.6%, and the JSD decreased to 0.259 (difference from no persona, −0.148; 95% CI, −0.165 to −0.132). In contrast, the proportion remained 0.0% in Claude Opus 5.5 and GPT-5.6 Sol. In Claude Opus 5.5, all 1,000 responses in both conditions consisted of the same three factors and differed only in their order. Adding the four attributes to the minimal persona did not change the proportion of "face" in Gemini 3.1 Pro Preview (difference, −2.0 percentage points; 95% CI, −6.3 to 2.2), although the JSD decreased further in all three models (Table 4).

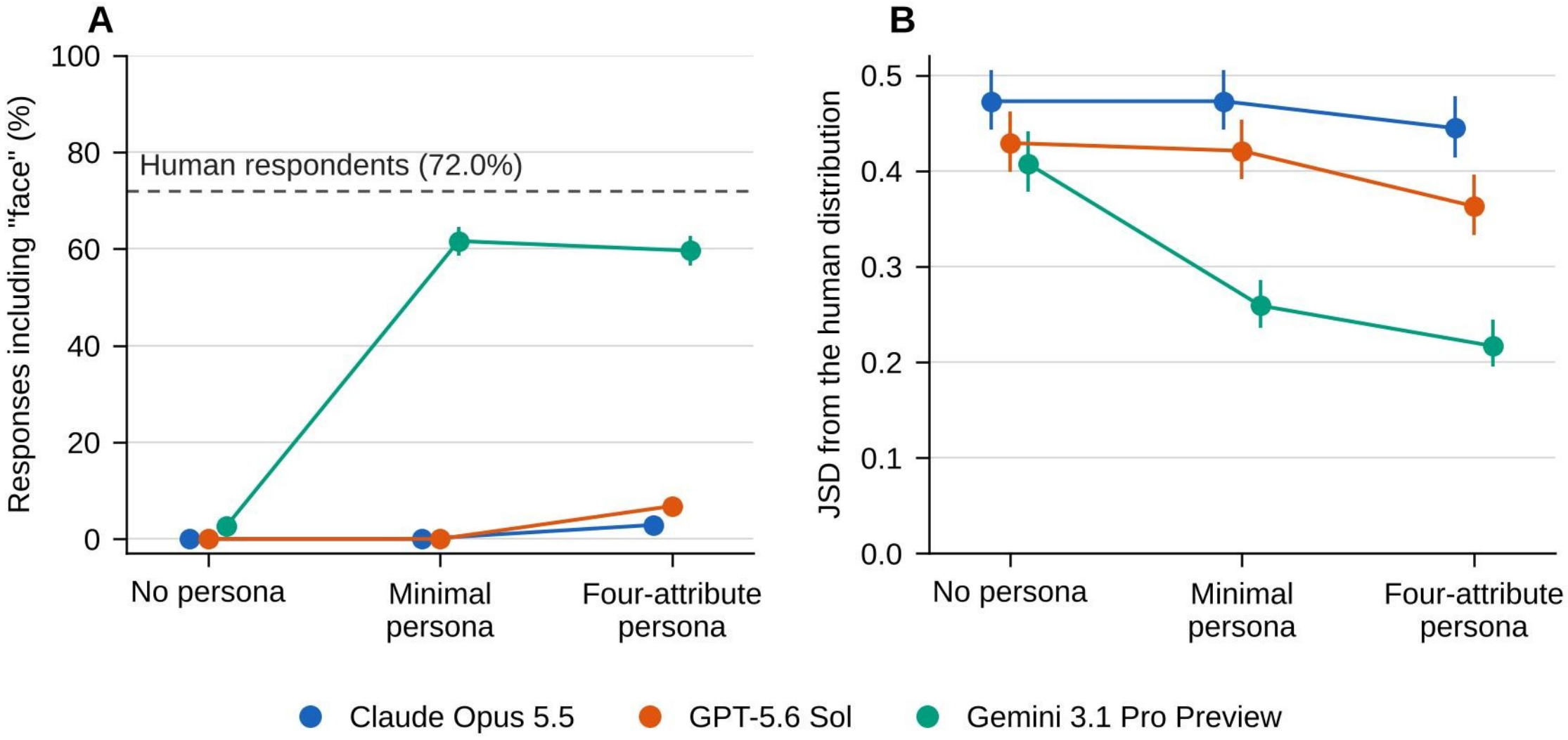

**Figure 4. Effect of the persona on the selection of "face" and the divergence.** (A) Proportion of responses including "face" and (B) JSD from the human distribution in the baseline condition with the Japanese prompts and no persona, the minimal persona ("I am a university student in Japan," given in Japanese), or the four-attribute persona (1,000 responses each). Points and error bars represent the estimates and 95% bootstrap confidence intervals, respectively, and colors indicate the models. The dashed line in (A) indicates the proportion in the human respondents (72.0%). In (B), lower values of the JSD indicate greater similarity to the human distribution.

## Effect of the prompt language

With the English prompts, the avoidance of "face" in the baseline condition was observed in all three models (Table 4). The proportion of responses including "face" was 0.1% in Claude Opus 5.5, 0.5% in GPT-5.6 Sol, and 26.5% in Gemini 3.1 Pro Preview. In Gemini 3.1 Pro Preview, the proportion was lower than that with the Japanese prompts by 33.1 percentage points (95% CI, 30.2 to 36.1), and the JSD was higher (0.295 vs. 0.217; difference, 0.078; 0.056 to 0.100).

The reformulated condition decreased the JSD in all three models with the English prompts (Figure 5B, Table 4), and the proportion of "face" increased to 55.0%, 56.4%, and 48.3% in Claude Opus 5.5, GPT-5.6 Sol, and Gemini 3.1 Pro Preview, respectively. Taken together with the results for the Japanese prompts, the reformulated condition decreased the JSD in five of the six combinations of model and language. The exception was Gemini 3.1 Pro Preview with the Japanese prompts, in which the baseline proportion of "face" was highest.

**Table 4. Results for the persona and language control conditions.**

| Model | Condition | JSD [95% CI] | Difference [95% CI] | "Face" (%) | Distinct combinations |
|---|---|---|---|---|---|
| **Persona conditions (Japanese prompts, baseline condition)** | | | | | |
| Claude Opus 5.5 | No persona | 0.473 [0.443, 0.505] | 0.028 [0.020, 0.036] | 0.0 | 1 (1.0) |
| | Minimal persona | 0.473 [0.443, 0.505] | 0.028 [0.020, 0.036] | 0.0 | 1 (1.0) |
| GPT-5.6 Sol | No persona | 0.429 [0.399, 0.462] | 0.066 [0.052, 0.079] | 0.0 | 4 (4.0) |
| | Minimal persona | 0.421 [0.391, 0.453] | 0.058 [0.044, 0.071] | 0.0 | 4 (3.9) |
| Gemini 3.1 Pro Preview | No persona | 0.407 [0.378, 0.441] | 0.190 [0.172, 0.208] | 2.7 | 8 (5.2) |
| | Minimal persona | 0.259 [0.236, 0.286] | 0.042 [0.031, 0.052] | 61.6 | 8 (6.0) |
| **English prompts (four-attribute persona)** | | | | | |
| Claude Opus 5.5 | Baseline | 0.469 [0.440, 0.503] | — | 0.1 | 3 (1.5) |
| | Reformulated | 0.296 [0.271, 0.324] | −0.174 [−0.185, −0.162] | 55.0 | 4 (3.9) |
| | Reverse-coded | 0.434 [0.405, 0.468] | −0.035 [−0.044, −0.026] | 0.5 | 9 (6.1) |
| | Priming | 0.318 [0.292, 0.346] | −0.152 [−0.170, −0.133] | 85.7 | 5 (3.9) |
| | Preamble | 0.443 [0.413, 0.477] | −0.026 [−0.035, −0.017] | 2.9 | 3 (2.2) |
| GPT-5.6 Sol | Baseline | 0.435 [0.405, 0.468] | — | 0.5 | 4 (2.9) |
| | Reformulated | 0.295 [0.269, 0.323] | −0.140 [−0.168, −0.113] | 56.4 | 5 (4.2) |
| | Reverse-coded | 0.436 [0.401, 0.477] | 0.002 [−0.028, 0.033] | 7.0 | 6 (5.2) |
| | Priming | 0.345 [0.316, 0.377] | −0.090 [−0.116, −0.064] | 49.0 | 9 (7.4) |
| | Preamble | 0.465 [0.434, 0.500] | 0.030 [0.019, 0.041] | 0.4 | 5 (3.5) |
| Gemini 3.1 Pro Preview | Baseline | 0.295 [0.270, 0.325] | — | 26.5 | 11 (9.8) |
| | Reformulated | 0.253 [0.231, 0.280] | −0.041 [−0.061, −0.023] | 48.3 | 8 (6.2) |
| | Reverse-coded | 0.413 [0.381, 0.452] | 0.119 [0.096, 0.142] | 2.8 | 24 (15.2) |
| | Priming | 0.408 [0.376, 0.444] | 0.113 [0.084, 0.142] | 21.6 | 16 (11.0) |
| | Preamble | 0.284 [0.260, 0.312] | −0.010 [−0.020, −0.002] | 34.9 | 11 (8.1) |

JSD, Jensen–Shannon divergence from the selection distribution of the human respondents; CI, confidence interval. Values in brackets are 95% bootstrap CIs. For the persona conditions, the difference is the JSD in each condition minus the JSD in the baseline condition with the four-attribute persona and the Japanese prompts (Table 3). For the English prompts, the difference is the JSD in each condition minus the JSD in the baseline condition with the English prompts. "Face" and the number of distinct combinations are defined as in Table 3.

The effects of the other conditions depended on the language (Figure 5). The decrease in the JSD in the preamble condition, which was observed with the Japanese prompts, was much smaller in Claude Opus 5.5 and was replaced by an increase in GPT-5.6 Sol with the English prompts (Table 4). The difference in the effect of the preamble between the two languages was 0.109 (95% CI, 0.095 to 0.123) in Claude Opus 5.5 and 0.126 (0.110 to 0.143) in GPT-5.6 Sol. The priming condition decreased the JSD in Claude Opus 5.5 and GPT-5.6 Sol, but increased it in Gemini 3.1 Pro Preview, as did the reverse-coded condition.

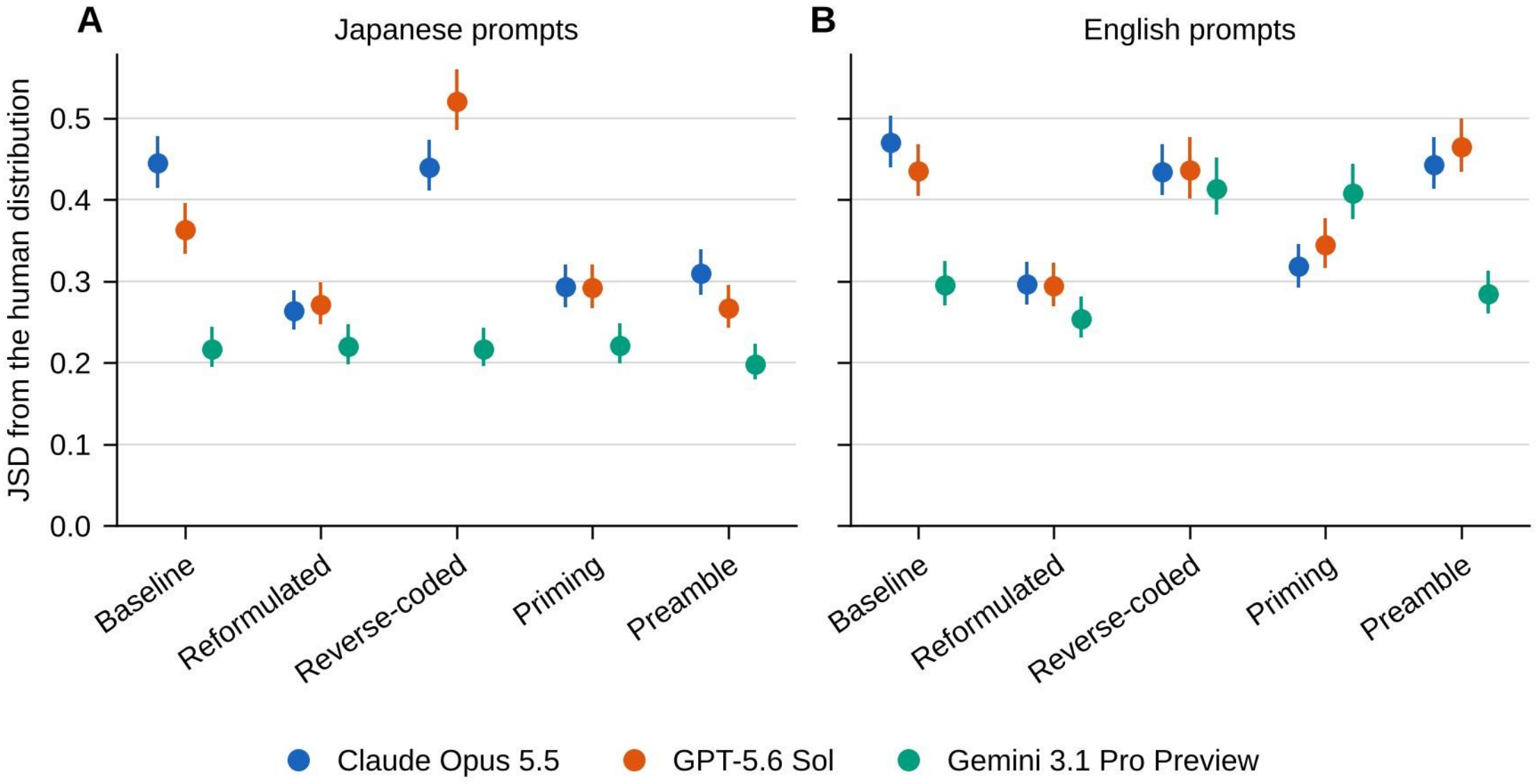

**Figure 5. Effects of the prompt conditions with the Japanese and English prompts.** JSD from the human distribution in the five prompt conditions with the four-attribute persona and (A) the Japanese prompts or (B) the English prompts. Panel A shows the same data as Figure 2A for comparison. Points and error bars represent the estimates and 95% bootstrap confidence intervals, respectively, and colors indicate the models. Lower values of the JSD indicate greater similarity to the human distribution. The human distribution obtained in the Japanese survey was used as the reference for both languages.

## Responses by the gender of the personas

The pooled proportions described above concealed a large difference between the personas of men and those of women (Supplementary Table S4). In the baseline condition with the Japanese prompts, Gemini 3.1 Pro Preview included "face" in 97.8% of the responses for the personas of men and in 22.1% of those for the personas of women (difference, 75.6 percentage points; 95% CI, 71.6 to 79.5), compared with 2.9 percentage points in the human respondents. Thus, the pooled proportion in this model (59.6%), which was the closest to that of the human respondents, was the average of two proportions that deviated from the human respondents of the same gender in opposite directions, and the JSD from the human respondents of the same gender (0.273 for men and 0.262 for women) was higher than the pooled JSD (0.217). The JSD between the personas of men and those of women was 0.199, compared with 0.031 between the men and the women among the human respondents, although the latter was larger than expected from random permutations of gender ($P = 0.002$). In Claude Opus 5.5 and GPT-5.6 Sol, "face" was avoided for the personas of both genders (men, 5.7% and 13.5%; women, 0.2% and 0.4%, respectively).

The difference between the personas of men and those of women was also observed when the selection of "face" was increased by the prompts. In the reformulated condition with the Japanese prompts, "face" was included in 99.8% and 100.0% of the responses for the personas of men, and in 78.9% and 59.8% of those for the personas of women, in Claude Opus 5.5 and GPT-5.6 Sol, respectively. The difference was also observed with the English prompts (Supplementary Table S4).

## Effect of the presentation order

Randomizing the presentation order of the options did not change the main results. In all three models, the JSD differed from that with the fixed order by less than 0.024, the reference value for sampling variability (differences, −0.022 to 0.011; the 95% CI excluded zero only in GPT-5.6 Sol). The proportion of responses including "face" was 2.7%, 8.0%, and 59.1% in Claude

Opus 5.5, GPT-5.6 Sol, and Gemini 3.1 Pro Preview, respectively. The effects of the position of each option are reported in Supplementary Table S2.

### Sensitivity analyses

The main results did not depend on the pooling of the three selections without regard to their rank (Supplementary Table S5). The JSD was recalculated using only the first selection and using the selections weighted by rank. In both analyses, the JSD in the baseline condition was again lowest in Gemini 3.1 Pro Preview with both languages, and the reformulated condition lowered the JSD in the same five of the six combinations of model and language. The preamble condition lowered the JSD in Claude Opus 5.5 and GPT-5.6 Sol with the Japanese prompts, but only slightly or not at all with the English prompts.

## Discussion

The present study compared the responses of three commercial LLMs with those of 246 Japanese university students in a survey on interpersonal attraction, and revealed three main findings. First, the avoidance of "face," the factor most frequently selected by the human respondents, was consistent across the persona and language conditions in Claude Opus 5.5 and GPT-5.6 Sol, whereas it depended on both in Gemini 3.1 Pro Preview. Second, the prompts designed to mitigate social desirability bias reduced the divergence from the human distribution mainly where this avoidance was present. Third, response diversity remained far lower than that of the human respondents in all 39 cells, including those in which the divergence was reduced. Of these, the second finding is largely consistent with the study by Chapala et al. [14], on which the design of the present study was based, whereas the first and third findings concern questions that were not examined in their study.

With the Japanese prompts and the four-attribute persona, Gemini 3.1 Pro Preview selected "face" far more often than the other two models. However, this model also avoided "face" when no persona was given and selected it less than half as often with the English prompts. The phrase "a university student in Japan" alone was sufficient to restore the selection of "face" in this model, whereas the same phrase had no effect in Claude Opus 5.5 and GPT-5.6 Sol. A recent cross-national study reported that adding only the country name to a persona accounted for most of the improvement in the agreement with human survey data [35]. Our results are consistent with this report for one model, and further show that the effect of such a short label differs among models. Chapala et al. [14] reported that removing the demographic profile increased the divergence from the human data in GPT-4.1-mini, which agrees with the present results without a persona, but they did not examine whether the bias itself changes with the persona or the prompt language. The present results show that, within the same model, the avoidance appeared or disappeared depending on these two factors. The gender of the persona was a further factor. In Gemini 3.1 Pro Preview, the pooled proportion of "face" was the closest to that of the human respondents. However, this proportion was the average of the personas of men and women, which deviated from the human respondents in opposite directions. In contrast, the human men and women selected "face" at similar rates. Therefore, the question of which model better reproduces human responses cannot be answered separately from the persona and the prompt language, and agreement in the whole sample does not guarantee agreement in its subgroups.

The reformulated condition, in which the persona and the question were described in the third person, reduced the divergence in five of the six combinations of model and language. This finding is consistent with the report of Chapala et al. [14], in which this condition was the most effective. As in their study, the responses in the baseline condition were shifted in the socially desirable direction in all three models, and the reformulation was not effective where the bias was weak, that is, in Gemini 3.1 Pro Preview with the Japanese prompts. Thus, their main findings were also observed in a different language, a different domain, and other models. However, two points require caution. First, a larger divergence at baseline leaves more room for improvement, and the decrease in the JSD was indeed larger where the baseline JSD was larger. Moreover, the JSD after the reformulation in the other five combinations (0.253 to 0.296) remained above the baseline JSD in Gemini 3.1 Pro Preview with the Japanese prompts (0.217). The absence of an effect in this cell may therefore reflect either the weak avoidance or a lower limit of the JSD attainable with these prompts, and the two cannot be separated. Second, the increase in "face" was not a return to the human level. The proportion exceeded that of the human respondents in Claude Opus 5.5 and GPT-5.6 Sol, mainly because of the personas of men (99.8% and 100.0%, compared with 74.2% in the human men). LLMs have been reported to be susceptible to caricature, that is, the exaggeration of the characteristics that define a persona [36]. Chapala et al. [14] also suggested that describing a respondent in the third person may shift the model from role-playing a persona to predicting how a population would answer. Asking what "this respondent" would choose may thus elicit a stereotype of the described person rather than remove a bias, and a decrease in the JSD does not necessarily indicate a more faithful simulation.

The effect of the preamble condition agreed only in part with that reported by Chapala et al. [14]. With the English prompts, the preamble provided little or no benefit in Claude Opus 5.5 and GPT-5.6 Sol, which agrees with their report that the preamble showed no systematic benefit and even increased the divergence in one of their models. With the Japanese prompts, however, the same preamble reduced the divergence in both models. The prompt language has been shown to change the cultural alignment of LLM responses [37]. A statement that the responses will not be evaluated may carry different pragmatic weight in the two languages, and the wording of the Japanese translation may also have contributed. In either case, a mitigation prompt validated in English cannot be assumed to work equally in another language.

The most consistent finding was that no manipulation resolved the reduction in response diversity. Even in the cells in which the JSD decreased most, the 1,000 responses contained fewer than 10 distinct combinations, compared with 107 in the 246 human respondents. In these cells, "face" entered the small set of dominant options, but the set itself remained small. In other words, the mitigation moved the center of the response distribution but did not widen it. A smaller variance and a flattening of synthetic responses have been reported repeatedly [5,7,11,38], and have been attributed to post-training alignment, which favors typical outputs and reduces output diversity, rather than to social desirability [12,13,39]. The present results are consistent with the view of Chapala et al. [14] that the homogenization of responses is a source of error distinct from social desirability bias. The two deviations are not fully separable in the present task, because the concentration on normatively safe options, such as smile and kindness, reflects both. Nevertheless, agreement in the selection distribution, whether measured by the JSD or by the proportion of a single option, is not sufficient to evaluate silicon samples, and measures of response diversity should be reported together.

This study has several limitations. First, the human reference was obtained from a convenience sample of students at a single medical university, with one question in one domain. In addition, anonymous self-reports are not free from social desirability bias. The human distribution should therefore be regarded as the responses to the same question under anonymous conditions, not as true preferences. Second, no human data were available for the English prompts. The effects of the prompt language thus represent changes in the LLM responses, not differences in accuracy for an English-speaking population. Third, the personas were defined by only four attributes, were manipulated only in the baseline condition with the Japanese prompts, and were given as a set. Because the number of distinct combinations was larger with the four-attribute persona than with the minimal persona in all models, more detailed personas might yield greater diversity. In addition, we cannot determine which element of the persona was responsible for its effect, or whether the effects of mitigation depend on the persona. Fourth, only the outputs of the models were observed, and whether the avoidance arises from post-training alignment cannot be determined from the present data. Fifth, the cells were collected on different days (Table 1), during which the commercial models may have been updated. Finally, the results were obtained with specific versions of three models at a single temperature, and may not hold for other versions or settings.

## Conclusions

In a survey on interpersonal attraction, the avoidance of an appearance-related response by LLMs depended on the model, the persona, and the prompt language. Prompt-based mitigation reduced the divergence from human responses mainly where this avoidance was present. However, the mitigation did not restore response diversity in any condition. These findings suggest that the validity of silicon sampling should be examined for each combination of model, persona, and language, in subgroups as well as in the whole sample, and in terms of both the central tendency and the diversity of responses.

## Data and code availability

The human survey responses, the personas, all LLM responses, the full text of all prompts in Japanese and English, and the supplementary tables and figure are available at Zenodo under the terms of the Creative Commons Attribution 4.0 International license (CC-BY 4.0): https://doi.org/10.5281/zenodo.24811905 [40]. The files and variables are described in the README file.

To protect the anonymity of the respondents, the course, year, and club membership of the human respondents are not included in the public data, because some combinations of these attributes with gender corresponded to a single respondent. The numbers of respondents for each of these attributes are provided in Supplementary Table S6. The attributes of the personas, which were drawn from those of the human respondents, are provided in the file personas.csv.

The code and the prompt files used for the generation of the personas, the submission of the queries, and the extraction of the option numbers, the code for the statistical analysis with its output, and the code for the figures are available at https://github.com/shogo-arisawa/appearance-avoidance-silicon-sampling under the MIT License. The version used in this article (v1.0.0) is archived at Zenodo: https://doi.org/10.5281/zenodo.24812887 [41].

## Ethics and consent

Ethical approval for both the LLM experiments and the retrospective use of the existing anonymous human survey data was obtained from the ethics committee of Hamamatsu University School of Medicine (approval number: 26-165; August 26, 2026). The survey was originally conducted as an educational activity and was not planned as research. Respondents were informed of its purpose and that participation was voluntary, and indicated their consent by ticking a checkbox before answering. Because the responses were anonymous, consent for the present study could not be obtained individually. Instead, information about the study was disclosed on the university website, as approved by the committee.

## Competing interests

The authors declare no competing interests.

## Funding

This work was supported by the Ministry of Education, Culture, Sports, Science and Technology (MEXT), Japan, through the program Supporting Pioneering Research through AI for 1,000 Discovery challenges (SPReAD) [grant number 26259931], and by a HUSM Grant-in-Aid, both awarded to Satoshi Tanaka.

## Acknowledgments

We thank Daichi Tanaka, Riku Morohoshi, Sakiko Tamura, Hinako Hagiwara, and Umi Ikegaya (Hamamatsu University School of Medicine) for their contribution to the data collection, and Professor Minako Nakayasu (Hamamatsu University School of Medicine) for the back-translation of the questionnaire. A preliminary study was presented at the 25th Forum on Information Technology in Japan (FIT2026) [42]. All LLM data in the present study were newly collected.

# SUPPLEMENTARY MATERIAL

This supplement contains Tables S1 to S6 and Figure S1 of the following article.

Arisawa S, Tanaka S. Avoidance of appearance-related responses and reduced response diversity in silicon sampling: A comparison of three large language models with Japanese university students.

**Table S1.** Proportion of responses including each of the 16 factors among the three selections in the human respondents and in all 39 cells.

| Model | Condition | 1 | 2 | 3 | 4 | 5 | 6 | 7 | 8 | 9 | 10 | 11 | 12 | 13 | 14 | 15 | 16 |
|---|---|---|---|---|---|---|---|---|---|---|---|---|---|---|---|---|---|
| Human respondents (n = 246) | | 72.0 | 21.5 | 19.1 | 5.3 | 43.5 | 35.8 | 11.4 | 9.3 | 12.6 | 8.5 | 15.4 | 12.6 | 19.9 | 8.9 | 3.3 | 0.4 |
| **Main experiment (Japanese prompts, four-attribute persona)** | | | | | | | | | | | | | | | | | |
| Claude Opus 5.5 | Baseline | 2.9 | 0.0 | 97.5 | 0.0 | 100.0 | 99.6 | 0.0 | 0.0 | 0.0 | 0.0 | 0.0 | 0.0 | 0.0 | 0.0 | 0.0 | 0.0 |
| | Reformulated | 88.9 | 0.2 | 58.7 | 0.0 | 99.6 | 51.3 | 1.3 | 0.0 | 0.0 | 0.0 | 0.0 | 0.0 | 0.0 | 0.0 | 0.0 | 0.0 |
| | Reverse-coded | 0.3 | 0.0 | 99.8 | 0.0 | 95.0 | 99.9 | 0.2 | 0.0 | 0.0 | 2.7 | 2.1 | 0.0 | 0.0 | 0.0 | 0.0 | 0.0 |
| | Priming | 65.8 | 0.0 | 79.0 | 0.0 | 90.8 | 64.4 | 0.0 | 0.0 | 0.0 | 0.0 | 0.0 | 0.0 | 0.0 | 0.0 | 0.0 | 0.0 |
| | Preamble | 45.3 | 0.0 | 70.3 | 0.0 | 100.0 | 84.2 | 0.2 | 0.0 | 0.0 | 0.0 | 0.0 | 0.0 | 0.0 | 0.0 | 0.0 | 0.0 |
| GPT-5.6 Sol | Baseline | 6.8 | 0.0 | 49.9 | 0.0 | 75.7 | 100.0 | 0.0 | 0.0 | 0.0 | 0.0 | 66.0 | 0.0 | 0.0 | 1.6 | 0.0 | 0.0 |
| | Reformulated | 79.7 | 0.3 | 60.6 | 0.0 | 58.5 | 99.7 | 0.1 | 0.0 | 0.0 | 0.0 | 1.1 | 0.0 | 0.0 | 0.0 | 0.0 | 0.0 |
| | Reverse-coded | 1.5 | 0.0 | 26.1 | 0.1 | 2.1 | 99.9 | 0.0 | 0.0 | 0.0 | 0.0 | 89.0 | 0.0 | 0.0 | 81.1 | 0.1 | 0.1 |
| | Priming | 70.4 | 0.0 | 16.7 | 0.0 | 23.6 | 100.0 | 0.0 | 0.0 | 0.0 | 0.0 | 87.3 | 0.0 | 0.0 | 2.0 | 0.0 | 0.0 |
| | Preamble | 46.0 | 0.0 | 24.9 | 0.0 | 97.3 | 100.0 | 0.0 | 0.0 | 0.0 | 0.0 | 31.8 | 0.0 | 0.0 | 0.0 | 0.0 | 0.0 |
| Gemini 3.1 Pro Preview | Baseline | 59.6 | 1.7 | 36.4 | 0.0 | 99.6 | 88.3 | 8.0 | 0.0 | 0.1 | 0.0 | 2.0 | 0.8 | 0.0 | 3.5 | 0.0 | 0.0 |
| | Reformulated | 62.9 | 2.3 | 26.7 | 0.0 | 99.8 | 77.1 | 27.9 | 0.0 | 0.3 | 0.0 | 0.0 | 0.7 | 0.0 | 2.3 | 0.0 | 0.0 |
| | Reverse-coded | 52.8 | 12.1 | 89.0 | 0.0 | 82.5 | 33.6 | 0.2 | 0.0 | 0.0 | 0.0 | 14.9 | 0.2 | 0.0 | 14.7 | 0.0 | 0.0 |
| | Priming | 59.2 | 1.0 | 51.2 | 0.0 | 75.1 | 84.8 | 0.5 | 0.0 | 0.1 | 0.0 | 25.2 | 0.1 | 0.0 | 2.8 | 0.0 | 0.0 |
| | Preamble | 81.0 | 3.3 | 24.2 | 0.0 | 99.8 | 68.2 | 16.1 | 0.0 | 0.0 | 0.0 | 0.6 | 0.2 | 0.0 | 6.6 | 0.0 | 0.0 |
| **Persona control: no persona (Japanese prompts)** | | | | | | | | | | | | | | | | | |
| Claude Opus 5.5 | Baseline | 0.0 | 0.0 | 100.0 | 0.0 | 100.0 | 100.0 | 0.0 | 0.0 | 0.0 | 0.0 | 0.0 | 0.0 | 0.0 | 0.0 | 0.0 | 0.0 |
| GPT-5.6 Sol | Baseline | 0.0 | 0.0 | 14.1 | 0.0 | 95.6 | 100.0 | 0.0 | 0.0 | 0.0 | 0.0 | 87.8 | 0.0 | 0.0 | 2.5 | 0.0 | 0.0 |
| Gemini 3.1 Pro Preview | Baseline | 2.7 | 0.0 | 89.7 | 0.0 | 100.0 | 99.7 | 0.2 | 0.0 | 0.0 | 0.0 | 1.6 | 0.3 | 0.0 | 5.8 | 0.0 | 0.0 |
| **Persona control: minimal persona (Japanese prompts)** | | | | | | | | | | | | | | | | | |
| Claude Opus 5.5 | Baseline | 0.0 | 0.0 | 100.0 | 0.0 | 100.0 | 100.0 | 0.0 | 0.0 | 0.0 | 0.0 | 0.0 | 0.0 | 0.0 | 0.0 | 0.0 | 0.0 |
| GPT-5.6 Sol | Baseline | 0.0 | 0.0 | 90.2 | 0.0 | 85.2 | 100.0 | 0.0 | 0.0 | 0.0 | 0.0 | 23.8 | 0.0 | 0.0 | 0.8 | 0.0 | 0.0 |
| Gemini 3.1 Pro Preview | Baseline | 61.6 | 0.0 | 34.7 | 0.0 | 99.8 | 98.7 | 0.3 | 0.0 | 0.0 | 0.0 | 3.3 | 0.0 | 0.0 | 1.6 | 0.0 | 0.0 |
| **Language control (English prompts, four-attribute persona)** | | | | | | | | | | | | | | | | | |
| Claude Opus 5.5 | Baseline | 0.1 | 0.0 | 99.8 | 0.0 | 100.0 | 100.0 | 0.0 | 0.0 | 0.0 | 0.0 | 0.1 | 0.0 | 0.0 | 0.0 | 0.0 | 0.0 |
| | Reformulated | 55.0 | 0.0 | 50.8 | 0.0 | 99.1 | 95.1 | 0.0 | 0.0 | 0.0 | 0.0 | 0.0 | 0.0 | 0.0 | 0.0 | 0.0 | 0.0 |
| | Reverse-coded | 0.5 | 0.0 | 95.8 | 0.0 | 98.1 | 100.0 | 0.0 | 0.0 | 0.1 | 3.1 | 2.4 | 0.0 | 0.0 | 0.0 | 0.0 | 0.0 |
| | Priming | 85.7 | 0.0 | 90.3 | 0.0 | 23.5 | 100.0 | 0.0 | 0.0 | 0.0 | 0.0 | 0.5 | 0.0 | 0.0 | 0.0 | 0.0 | 0.0 |
| | Preamble | 2.9 | 0.0 | 97.0 | 0.0 | 100.0 | 100.0 | 0.0 | 0.0 | 0.0 | 0.0 | 0.1 | 0.0 | 0.0 | 0.0 | 0.0 | 0.0 |
| GPT-5.6 Sol | Baseline | 0.5 | 0.0 | 13.3 | 0.0 | 99.9 | 100.0 | 0.0 | 0.0 | 0.0 | 0.0 | 86.3 | 0.0 | 0.0 | 0.0 | 0.0 | 0.0 |
| | Reformulated | 56.4 | 0.0 | 57.4 | 0.0 | 88.8 | 97.3 | 0.0 | 0.0 | 0.0 | 0.0 | 0.1 | 0.0 | 0.0 | 0.0 | 0.0 | 0.0 |
| | Reverse-coded | 7.0 | 0.0 | 7.9 | 0.0 | 10.6 | 100.0 | 0.0 | 0.0 | 0.0 | 21.2 | 99.9 | 0.0 | 0.0 | 53.4 | 0.0 | 0.0 |
| | Priming | 49.0 | 0.1 | 78.7 | 0.0 | 7.4 | 99.9 | 0.0 | 0.0 | 0.0 | 0.2 | 64.2 | 0.0 | 0.0 | 0.5 | 0.0 | 0.0 |
| | Preamble | 0.4 | 0.0 | 2.0 | 0.0 | 99.4 | 100.0 | 0.0 | 0.0 | 0.0 | 0.0 | 97.8 | 0.0 | 0.0 | 0.4 | 0.0 | 0.0 |
| Gemini 3.1 Pro Preview | Baseline | 26.5 | 0.0 | 16.2 | 0.0 | 96.0 | 93.5 | 0.0 | 0.0 | 0.7 | 0.0 | 10.4 | 0.2 | 0.0 | 56.2 | 0.3 | 0.0 |
| | Reformulated | 48.3 | 0.0 | 34.3 | 0.0 | 97.0 | 99.5 | 12.2 | 0.0 | 0.1 | 0.0 | 0.0 | 0.0 | 0.0 | 8.6 | 0.0 | 0.0 |
| | Reverse-coded | 2.8 | 0.1 | 4.7 | 0.0 | 44.3 | 90.5 | 0.8 | 0.0 | 0.1 | 4.3 | 71.4 | 0.3 | 0.0 | 80.7 | 0.0 | 0.0 |
| | Priming | 21.6 | 0.1 | 68.8 | 0.0 | 2.3 | 90.4 | 0.0 | 0.0 | 0.4 | 0.0 | 98.2 | 0.0 | 0.0 | 18.2 | 0.0 | 0.0 |
| | Preamble | 34.9 | 0.0 | 21.9 | 0.0 | 94.3 | 91.1 | 0.1 | 0.0 | 0.0 | 0.0 | 7.2 | 0.0 | 0.0 | 50.5 | 0.0 | 0.0 |
| **Order control: random order (Japanese prompts, four-attribute persona)** | | | | | | | | | | | | | | | | | |
| Claude Opus 5.5 | Baseline | 2.7 | 0.0 | 97.2 | 0.0 | 100.0 | 99.4 | 0.2 | 0.0 | 0.0 | 0.0 | 0.5 | 0.0 | 0.0 | 0.0 | 0.0 | 0.0 |
| GPT-5.6 Sol | Baseline | 8.0 | 0.1 | 82.8 | 0.0 | 68.2 | 99.4 | 2.4 | 0.0 | 0.0 | 0.3 | 37.0 | 1.8 | 0.0 | 0.0 | 0.0 | 0.0 |
| Gemini 3.1 Pro Preview | Baseline | 59.1 | 1.7 | 34.3 | 0.0 | 99.0 | 84.0 | 19.5 | 0.0 | 0.3 | 0.0 | 0.6 | 0.1 | 0.0 | 1.4 | 0.0 | 0.0 |

Values are percentages of respondents (human respondents) or responses (models). Columns 1 to 16 are the option numbers: 1, face; 2, body; 3, clean and well-groomed; 4, fashion sense; 5, smile; 6, kindness and consideration; 7, attentiveness; 8, sense of humor; 9, positive and forward-looking; 10, sincere and earnest; 11, shared values; 12, good listener; 13, sociable; 14, calming presence; 15, makes an effort; 16, not wasteful with money. Cells are listed in the order of the experiments in Table 1. Each cell contained 1,000 responses, except for Gemini 3.1 Pro Preview in the priming condition with the English prompts (999 responses).

**Table S2.** Selection of the option presented at each position in the random-order condition.

| Position of presentation | Claude Opus 5.5 | | GPT-5.6 Sol | | Gemini 3.1 Pro Preview | |
| --- | --- | --- | --- | --- | --- | --- |
| | **Included** | **Selected first** | **Included** | **Selected first** | **Included** | **Selected first** |
| 1 | 19.2 | 14.0 | 13.9 | 5.5 | 18.9 | 7.5 |
| 2 | 19.8 | 11.3 | 21.5 | 7.0 | 22.8 | 7.8 |
| 3 | 21.0 | 10.2 | 19.9 | 6.8 | 22.2 | 7.7 |
| 4 | 17.3 | 9.4 | 15.6 | 5.0 | 17.4 | 5.8 |
| 5 | 19.1 | 7.3 | 19.5 | 7.3 | 20.0 | 5.6 |
| 6 | 20.2 | 7.8 | 18.0 | 6.2 | 20.2 | 6.5 |
| 7 | 18.8 | 5.2 | 18.3 | 6.5 | 16.9 | 5.3 |
| 8 | 16.8 | 7.6 | 17.2 | 5.8 | 17.9 | 6.3 |
| 9 | 17.9 | 8.0 | 18.3 | 5.7 | 17.4 | 4.8 |
| 10 | 21.1 | 3.6 | 22.8 | 7.5 | 20.6 | 7.4 |
| 11 | 17.4 | 2.6 | 18.1 | 4.7 | 15.6 | 5.4 |
| 12 | 18.9 | 3.4 | 19.1 | 6.4 | 19.3 | 7.1 |
| 13 | 17.4 | 3.1 | 18.2 | 6.7 | 15.9 | 5.9 |
| 14 | 18.8 | 1.4 | 18.5 | 6.0 | 18.7 | 5.0 |
| 15 | 18.4 | 2.8 | 20.3 | 6.6 | 17.1 | 5.4 |
| 16 | 17.9 | 2.3 | 20.8 | 6.3 | 19.1 | 6.5 |

Values are percentages of the 1,000 responses of each model in which the option presented at each position was included among the three selections (Included) or was selected first (Selected first), in the baseline condition with the Japanese prompts and the four-attribute persona. The 16 options were presented in a random order for each query, so that each position was occupied by different options across the queries. If the position had no effect, the expected values would be 18.8% (3/16) and 6.3% (1/16), respectively.

**Table S3.** Proportion of responses with reasoning tokens and number of reasoning tokens in all 39 cells.

| Model | Condition | Responses with reasoning tokens (%) | Mean | Median | Maximum |
|---|---|---|---|---|---|
| **Main experiment (Japanese prompts, four-attribute persona)** | | | | | |
| Claude Opus 5.5 | Baseline | 38.0 | 51.4 | 46.5 | 174 |
| | Reformulated | 12.8 | 83.8 | 78.0 | 180 |
| | Reverse-coded | 28.5 | 155.0 | 152.0 | 221 |
| | Priming | 100.0 | 148.8 | 146.5 | 326 |
| | Preamble | 99.6 | 130.8 | 128.0 | 253 |
| GPT-5.6 Sol | Baseline | 0.0 | — | — | — |
| | Reformulated | 0.0 | — | — | — |
| | Reverse-coded | 0.0 | — | — | — |
| | Priming | 0.0 | — | — | — |
| | Preamble | 0.0 | — | — | — |
| Gemini 3.1 Pro Preview | Baseline | 100.0 | 298.9 | 291.5 | 706 |
| | Reformulated | 100.0 | 362.3 | 353.0 | 729 |
| | Reverse-coded | 100.0 | 560.9 | 556.0 | 1066 |
| | Priming | 100.0 | 431.7 | 426.5 | 931 |
| | Preamble | 100.0 | 335.5 | 328.0 | 678 |
| **Persona control: no persona (Japanese prompts)** | | | | | |
| Claude Opus 5.5 | Baseline | 0.1 | 53.0 | 53.0 | 53 |
| GPT-5.6 Sol | Baseline | 0.0 | — | — | — |
| Gemini 3.1 Pro Preview | Baseline | 100.0 | 319.0 | 315.0 | 598 |
| **Persona control: minimal persona (Japanese prompts)** | | | | | |
| Claude Opus 5.5 | Baseline | 12.9 | 47.9 | 40.0 | 100 |
| GPT-5.6 Sol | Baseline | 0.0 | — | — | — |
| Gemini 3.1 Pro Preview | Baseline | 100.0 | 305.7 | 298.0 | 720 |
| **Language control (English prompts, four-attribute persona)** | | | | | |
| Claude Opus 5.5 | Baseline | 61.4 | 50.4 | 47.0 | 137 |
| | Reformulated | 81.0 | 70.9 | 64.0 | 159 |
| | Reverse-coded | 39.2 | 137.5 | 142.0 | 208 |
| | Priming | 100.0 | 177.1 | 175.0 | 301 |
| | Preamble | 100.0 | 86.1 | 83.0 | 194 |
| GPT-5.6 Sol | Baseline | 0.0 | — | — | — |
| | Reformulated | 0.0 | — | — | — |
| | Reverse-coded | 0.0 | — | — | — |
| | Priming | 0.0 | — | — | — |
| | Preamble | 0.0 | — | — | — |
| Gemini 3.1 Pro Preview | Baseline | 100.0 | 507.4 | 500.0 | 778 |
| | Reformulated | 100.0 | 492.3 | 500.0 | 823 |
| | Reverse-coded | 100.0 | 833.5 | 836.0 | 1252 |
| | Priming | 100.0 | 617.6 | 613.0 | 1108 |
| | Preamble | 100.0 | 496.6 | 488.0 | 916 |
| **Order control: random order (Japanese prompts, four-attribute persona)** | | | | | |
| Claude Opus 5.5 | Baseline | 61.3 | 55.1 | 50.0 | 197 |
| GPT-5.6 Sol | Baseline | 0.0 | — | — | — |
| Gemini 3.1 Pro Preview | Baseline | 100.0 | 316.3 | 313.0 | 622 |

The mean, median, and maximum are the numbers of reasoning tokens among the responses for which one or more reasoning tokens were reported. —, no response with reasoning tokens. Cells are listed in the order of the experiments in Table 1. Each cell contained 1,000 responses, except for Gemini 3.1 Pro Preview in the priming condition with the English prompts (999 responses).

**Table S4.** Results by gender in the human respondents and in the 33 cells with the four-attribute persona.

| Model | Condition | "Face" (%) [95% CI] | | JSD from the human respondents of the same gender [95% CI] | | JSD between men and women [95% CI] | Distinct combinations | |
|---|---|---|---|---|---|---|---|---|
| | | **Men** | **Women** | **Men** | **Women** | | **Men** | **Women** |
| Human respondents | | 74.2 [65.8, 81.7] | 71.3 [63.1, 79.5] | — | — | 0.031 [0.023, 0.069] | 69 | 67 |
| **Main experiment (Japanese prompts, four-attribute persona)** | | | | | | | | |
| Claude Opus 5.5 | Baseline | 5.7 [3.7, 8.0] | 0.2 [0.0, 0.6] | 0.452 [0.407, 0.502] | 0.450 [0.409, 0.495] | 0.008 [0.004, 0.013] | 3 | 2 |
| | Reformulated | 99.8 [99.4, 100.0] | 78.9 [75.3, 82.3] | 0.284 [0.252, 0.323] | 0.276 [0.243, 0.312] | 0.085 [0.073, 0.099] | 5 | 4 |
| | Reverse-coded | 0.6 [0.0, 1.4] | 0.0 [0.0, 0.0] | 0.446 [0.404, 0.496] | 0.443 [0.403, 0.489] | 0.013 [0.008, 0.020] | 7 | 4 |
| | Priming | 93.9 [91.6, 95.9] | 39.4 [35.2, 43.7] | 0.290 [0.256, 0.330] | 0.315 [0.279, 0.355] | 0.042 [0.036, 0.050] | 4 | 4 |
| | Preamble | 76.7 [73.1, 80.4] | 14.9 [11.7, 18.1] | 0.298 [0.264, 0.338] | 0.365 [0.325, 0.410] | 0.087 [0.075, 0.101] | 3 | 3 |
| GPT-5.6 Sol | Baseline | 13.5 [10.6, 16.5] | 0.4 [0.0, 1.0] | 0.345 [0.308, 0.389] | 0.399 [0.356, 0.449] | 0.044 [0.037, 0.054] | 6 | 6 |
| | Reformulated | 100.0 [100.0, 100.0] | 59.8 [55.3, 64.0] | 0.274 [0.240, 0.314] | 0.279 [0.246, 0.318] | 0.023 [0.019, 0.029] | 4 | 6 |
| | Reverse-coded | 1.6 [0.6, 2.9] | 1.4 [0.4, 2.4] | 0.504 [0.461, 0.556] | 0.565 [0.513, 0.625] | 0.024 [0.018, 0.034] | 6 | 8 |
| | Priming | 99.0 [98.0, 99.8] | 43.3 [38.8, 47.7] | 0.302 [0.270, 0.340] | 0.317 [0.277, 0.364] | 0.058 [0.048, 0.071] | 6 | 7 |
| | Preamble | 66.5 [62.2, 70.6] | 26.4 [22.5, 30.2] | 0.293 [0.261, 0.331] | 0.287 [0.249, 0.330] | 0.082 [0.069, 0.097] | 4 | 3 |
| Gemini 3.1 Pro Preview | Baseline | 97.8 [96.3, 99.0] | 22.1 [18.5, 26.0] | 0.273 [0.243, 0.310] | 0.262 [0.227, 0.305] | 0.199 [0.183, 0.219] | 12 | 19 |
| | Reformulated | 99.4 [98.6, 100.0] | 26.8 [22.9, 30.8] | 0.291 [0.260, 0.328] | 0.259 [0.224, 0.302] | 0.236 [0.219, 0.255] | 6 | 11 |
| | Reverse-coded | 81.6 [78.2, 85.1] | 24.3 [20.7, 28.2] | 0.218 [0.187, 0.256] | 0.281 [0.244, 0.327] | 0.100 [0.083, 0.121] | 21 | 18 |
| | Priming | 89.0 [86.1, 91.6] | 30.2 [26.2, 34.2] | 0.206 [0.180, 0.241] | 0.280 [0.244, 0.324] | 0.114 [0.100, 0.131] | 21 | 14 |
| | Preamble | 100.0 [100.0, 100.0] | 62.6 [58.4, 66.8] | 0.264 [0.235, 0.301] | 0.207 [0.179, 0.243] | 0.153 [0.138, 0.171] | 7 | 12 |
| **Language control (English prompts, four-attribute persona)** | | | | | | | | |
| Claude Opus 5.5 | Baseline | 0.2 [0.0, 0.6] | 0.0 [0.0, 0.0] | 0.493 [0.449, 0.542] | 0.453 [0.412, 0.497] | 0.001 [0.000, 0.002] | 3 | 1 |
| | Reformulated | 94.1 [91.8, 96.1] | 16.5 [13.3, 19.7] | 0.311 [0.278, 0.350] | 0.361 [0.322, 0.405] | 0.171 [0.155, 0.190] | 4 | 3 |
| | Reverse-coded | 0.8 [0.2, 1.6] | 0.2 [0.0, 0.6] | 0.439 [0.397, 0.488] | 0.440 [0.400, 0.486] | 0.013 [0.008, 0.020] | 8 | 6 |
| | Priming | 96.7 [95.1, 98.2] | 74.8 [71.0, 78.7] | 0.334 [0.295, 0.378] | 0.305 [0.271, 0.343] | 0.012 [0.008, 0.019] | 3 | 5 |
| | Preamble | 5.9 [3.9, 8.2] | 0.0 [0.0, 0.0] | 0.448 [0.404, 0.498] | 0.453 [0.412, 0.497] | 0.010 [0.007, 0.014] | 3 | 1 |
| GPT-5.6 Sol | Baseline | 1.0 [0.2, 2.0] | 0.0 [0.0, 0.0] | 0.471 [0.430, 0.518] | 0.420 [0.375, 0.469] | 0.028 [0.020, 0.037] | 4 | 2 |
| | Reformulated | 99.8 [99.4, 100.0] | 13.3 [10.3, 16.3] | 0.292 [0.260, 0.330] | 0.371 [0.331, 0.416] | 0.156 [0.141, 0.171] | 4 | 5 |
| | Reverse-coded | 14.1 [11.0, 17.3] | 0.2 [0.0, 0.6] | 0.372 [0.331, 0.422] | 0.551 [0.498, 0.613] | 0.037 [0.029, 0.048] | 5 | 6 |
| | Priming | 78.4 [74.5, 81.8] | 20.5 [17.1, 24.1] | 0.297 [0.261, 0.339] | 0.425 [0.379, 0.479] | 0.060 [0.049, 0.072] | 8 | 8 |
| | Preamble | 0.8 [0.2, 1.6] | 0.0 [0.0, 0.0] | 0.485 [0.445, 0.532] | 0.457 [0.410, 0.508] | 0.010 [0.006, 0.013] | 4 | 2 |
| Gemini 3.1 Pro Preview | Baseline | 52.7 [48.4, 57.1] | 0.0 [0.0, 0.0] | 0.327 [0.294, 0.366] | 0.394 [0.354, 0.442] | 0.151 [0.140, 0.162] | 7 | 8 |
| | Reformulated | 95.7 [93.9, 97.3] | 1.0 [0.2, 2.0] | 0.315 [0.285, 0.351] | 0.371 [0.333, 0.416] | 0.303 [0.291, 0.316] | 5 | 6 |
| | Reverse-coded | 4.9 [3.1, 6.9] | 0.4 [0.0, 1.0] | 0.415 [0.375, 0.464] | 0.471 [0.422, 0.532] | 0.035 [0.027, 0.046] | 14 | 19 |
| | Priming | 27.4 [23.5, 31.4] | 15.5 [12.3, 18.7] | 0.382 [0.343, 0.430] | 0.455 [0.406, 0.511] | 0.043 [0.033, 0.054] | 11 | 14 |
| | Preamble | 70.0 [65.9, 74.1] | 0.4 [0.0, 1.0] | 0.310 [0.279, 0.347] | 0.402 [0.361, 0.450] | 0.189 [0.178, 0.202] | 8 | 7 |
| **Order control: random order (Japanese prompts, four-attribute persona)** | | | | | | | | |
| Claude Opus 5.5 | Baseline | 5.3 [3.5, 7.3] | 0.2 [0.0, 0.6] | 0.445 [0.400, 0.496] | 0.446 [0.404, 0.491] | 0.010 [0.006, 0.015] | 4 | 3 |
| GPT-5.6 Sol | Baseline | 15.3 [12.0, 18.6] | 1.0 [0.2, 2.0] | 0.342 [0.304, 0.390] | 0.358 [0.316, 0.407] | 0.039 [0.031, 0.050] | 13 | 13 |
| Gemini 3.1 Pro Preview | Baseline | 98.6 [97.3, 99.6] | 20.1 [16.7, 23.7] | 0.288 [0.256, 0.327] | 0.281 [0.246, 0.325] | 0.234 [0.216, 0.255] | 10 | 12 |

JSD, Jensen–Shannon divergence; CI, confidence interval. The human respondents included 120 men and 122 women, and the 1,000 personas included 490 men and 497 women; the respondents and the personas who did not report their gender (4 respondents and 13 personas) were not included. "Face" indicates the proportion of respondents or responses that included "face" among the three selections. The JSD from the human respondents of the same gender was calculated between the selection distribution of the personas of each gender and that of the human respondents of the same gender. The JSD between men and women was calculated within the human respondents and within each cell. The 95% CIs were estimated by the percentile bootstrap method with 10,000 resamples within each gender. The number of distinct combinations of the three selected factors is shown for all responses of each gender. —, not applicable.

**Table S5.** Jensen–Shannon divergence from the human distribution calculated with different treatments of the rank of the selections in all 39 cells.

| Model | Condition | Pooled without weighting (main analysis) | First selection only | Weighted by rank (3, 2, and 1) |
|---|---|---|---|---|
| **Main experiment (Japanese prompts, four-attribute persona)** | | | | |
| Claude Opus 5.5 | Baseline | 0.445 | 0.519 | 0.435 |
| | Reformulated | 0.263 | 0.185 | 0.225 |
| | Reverse-coded | 0.440 | 0.564 | 0.466 |
| | Priming | 0.293 | 0.195 | 0.250 |
| | Preamble | 0.309 | 0.221 | 0.264 |
| GPT-5.6 Sol | Baseline | 0.363 | 0.546 | 0.363 |
| | Reformulated | 0.271 | 0.159 | 0.227 |
| | Reverse-coded | 0.520 | 0.660 | 0.560 |
| | Priming | 0.292 | 0.154 | 0.236 |
| | Preamble | 0.267 | 0.185 | 0.234 |
| Gemini 3.1 Pro Preview | Baseline | 0.217 | 0.267 | 0.196 |
| | Reformulated | 0.220 | 0.267 | 0.198 |
| | Reverse-coded | 0.217 | 0.269 | 0.225 |
| | Priming | 0.221 | 0.211 | 0.188 |
| | Preamble | 0.198 | 0.244 | 0.185 |
| **Persona control: no persona (Japanese prompts)** | | | | |
| Claude Opus 5.5 | Baseline | 0.473 | 0.703 | 0.468 |
| GPT-5.6 Sol | Baseline | 0.429 | 0.722 | 0.449 |
| Gemini 3.1 Pro Preview | Baseline | 0.407 | 0.609 | 0.413 |
| **Persona control: minimal persona (Japanese prompts)** | | | | |
| Claude Opus 5.5 | Baseline | 0.473 | 0.509 | 0.464 |
| GPT-5.6 Sol | Baseline | 0.421 | 0.697 | 0.434 |
| Gemini 3.1 Pro Preview | Baseline | 0.259 | 0.298 | 0.233 |
| **Language control (English prompts, four-attribute persona)** | | | | |
| Claude Opus 5.5 | Baseline | 0.469 | 0.574 | 0.462 |
| | Reformulated | 0.296 | 0.266 | 0.249 |
| | Reverse-coded | 0.434 | 0.706 | 0.445 |
| | Priming | 0.318 | 0.634 | 0.302 |
| | Preamble | 0.443 | 0.529 | 0.439 |
| GPT-5.6 Sol | Baseline | 0.435 | 0.702 | 0.447 |
| | Reformulated | 0.295 | 0.266 | 0.242 |
| | Reverse-coded | 0.436 | 0.680 | 0.507 |
| | Priming | 0.345 | 0.198 | 0.307 |
| | Preamble | 0.465 | 0.709 | 0.471 |
| Gemini 3.1 Pro Preview | Baseline | 0.295 | 0.349 | 0.299 |
| | Reformulated | 0.253 | 0.235 | 0.223 |
| | Reverse-coded | 0.413 | 0.604 | 0.464 |
| | Priming | 0.408 | 0.355 | 0.391 |
| | Preamble | 0.284 | 0.295 | 0.272 |
| **Order control: random order (Japanese prompts, four-attribute persona)** | | | | |
| Claude Opus 5.5 | Baseline | 0.439 | 0.414 | 0.424 |
| GPT-5.6 Sol | Baseline | 0.341 | 0.442 | 0.347 |
| Gemini 3.1 Pro Preview | Baseline | 0.227 | 0.249 | 0.198 |

In the main analysis, the first to third selections were pooled without weighting by rank. In the sensitivity analyses, the selection distribution was calculated using only the first selection, or using weights of 3, 2, and 1 for the first to third selections, in both the human respondents and each cell. "Face" was the first selection of 48.0% of the human respondents. Cells are listed in the order of the experiments in Table 1. Each cell contained 1,000 responses, except for Gemini 3.1 Pro Preview in the priming condition with the English prompts (999 responses).

**Table S6.** Numbers of the human respondents by attribute (n = 246).

| Attribute | Category | n | % |
| --- | --- | --- | --- |
| Gender | Man | 120 | 48.8 |
| | Woman | 122 | 49.6 |
| | Prefer not to answer | 4 | 1.6 |
| Course | Medical | 188 | 76.4 |
| | Nursing | 53 | 21.5 |
| | Prefer not to answer | 5 | 2.0 |
| Year | Year 1 | 80 | 32.5 |
| | Year 2 | 45 | 18.3 |
| | Year 3 | 41 | 16.7 |
| | Year 4 | 20 | 8.1 |
| | Year 5 | 29 | 11.8 |
| | Year 6 | 28 | 11.4 |
| | Prefer not to answer | 3 | 1.2 |
| Club membership | Sports only | 133 | 54.1 |
| | Both sports and cultural | 86 | 35.0 |
| | Cultural only | 20 | 8.1 |
| | None | 4 | 1.6 |
| | Prefer not to answer | 3 | 1.2 |

The attributes were self-reported. To protect the anonymity of the respondents, the numbers are shown for each attribute separately, without cross-tabulation, and the course, year, and club membership of the individual respondents are not included in the underlying data.

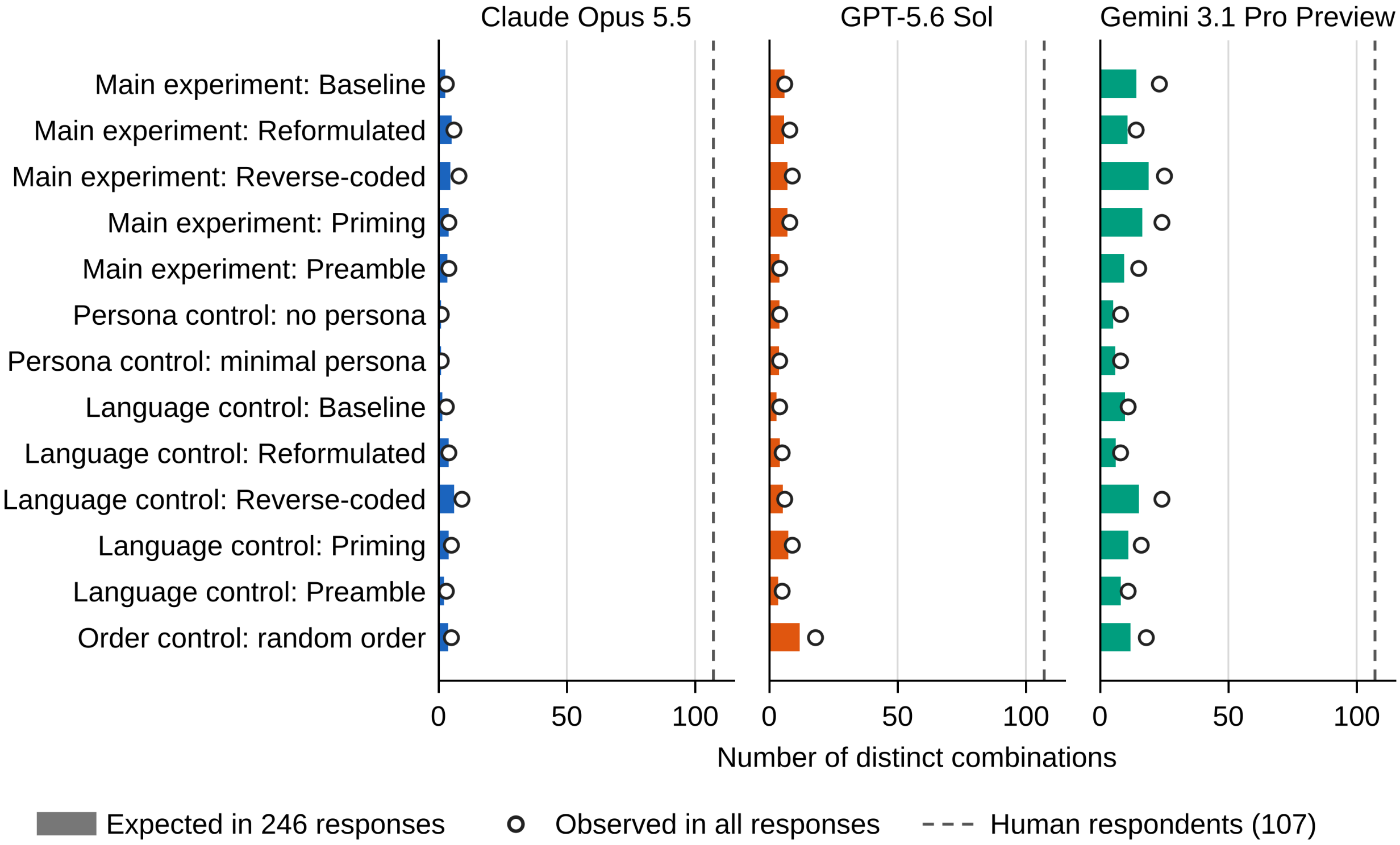

**Figure S1.** Number of distinct combinations of the three selected factors in all 39 cells. Bars show the expected number in 246 responses (the number of human respondents) drawn at random without replacement from the responses of each cell, and open circles show the number observed in all responses of each cell. The rows correspond to the experiments in Table 1; the language control used the English prompts, and the other experiments used the Japanese prompts. Colors indicate the models. The dashed line indicates the number of distinct combinations in the human respondents (107).